\documentclass[%
 reprint,twocolumn,
 superscriptaddress,
 amsmath,amssymb,
]{revtex4-2}

\usepackage[utf8]{inputenc}
\usepackage[english]{babel}
\usepackage[OT1]{fontenc}

\usepackage{graphicx, float}
  \graphicspath{{figures/}}
\usepackage{xcolor}

\usepackage[]{pgfplots}
\usepackage[]{tikz}

\usepackage{tabularx,}

\usepackage{siunitx}

\usepackage{hyperref}
\hypersetup{
    colorlinks=true,
    urlcolor=cyan,
    linkcolor=blue,
    filecolor=blue,
    citecolor=blue
}

\newcommand*\dif{\mathop{}\!\mathrm{d}}
\newcommand{\ima}{\mathrm{i}}
\newcommand{\eul}{\mathrm{e}}

\begin{document}
\title{Transmission Lens for Ultrasound Focusing in Water}

\author{Mariia Krasikova}
    \email{mariia.krasikova@tum.de}
    \affiliation{Chair of Vibroacoustics of Vehicles and Machines, Technical University of Munich, Garching b. München 85748, Germany}
    \affiliation{School of Physics and Engineering, ITMO University, St. Petersburg 197101, Russia}
    

\author{Sergey Tsysar}
    \affiliation{Shenzhen MSU-BIT University, Shenzhen 518172, China}
    \affiliation{Faculty of Physics, M. V. Lomonosov Moscow State University,  Moscow 119991, Russia}


\author{Anton Melnikov}
    \affiliation{Chair of Vibroacoustics of Vehicles and Machines, Technical University of Munich, Garching b. München 85748, Germany}
    

\author{Marcus Maeder}
    \affiliation{Chair of Vibroacoustics of Vehicles and Machines, Technical University of Munich, Garching b. München 85748, Germany}



\author{Steffen Marburg}
    \affiliation{Chair of Vibroacoustics of Vehicles and Machines, Technical University of Munich, Garching b. München 85748, Germany}

\date{\today}
             
\begin{abstract}
    Ultrasound focusing is one of the key aspects in a large variety of industrial and biomedical applications. While approaches relying on active devices are well established, passive techniques for ultrasound focusing are under rapid development, especially given the growing scientific interest in metamaterials. Effective focusing of ultrasound in the far zone using a passive structure remains a challenging engineering task due to the typically high levels of loss and the complex lens geometries. This work contributes to solving the problem by introducing a procedure that combines grating theory and analysis of acousto-structural interaction for the design of focusing lenses. Specifically, the design procedure is based on the tuning of 2D gratings, which are then utilized to construct an axially-symmetric geometry.
    The calculations are verified by measurements at 1 MHz using a 3D-printed polymer lens. As a main result, a distinct focal point is observed approximately 18 wavelengths from the lens. Numerical calculations also reveal extremely low reflection, with most of the energy being redistributed in the transmission zone. This work helps develop novel passive ultrasound-focusing devices.
\end{abstract}

\maketitle

\section{Introduction}
Ultrasound focusing represents a critical technology for a wide range of applications. For example, focusing is utilized in medicine for diagnostic imaging~\cite{jensen2007medical}, therapeutic ultrasound~\cite{terhaar2007high,ebbini2015ultrasoundguided}, drug delivery~\cite{delaney2022making,guerassimoff2025acoustic,tao2025narrative}, and wireless charging of implanted devices~\cite{zheng2025enhancing}. Microfluidic systems benefit from sound focusing as it allows for precise flow control and particle separation~\cite{xuan2010particle,zhang2020acoustic,gao2020acoustic}. The localization of acoustic energy is also 
used to enhance chemical reactions via sonochemical processes~\cite{hallez2016characterization,adamou2024ultrasonic,baker2025novel}. Industrial applications include non-destructive testing, contactless manipulation~\cite{mohanty2020contactless}, material processing~\cite{wadley1984acoustic}, and cleaning~\cite{fuchs2015ultrasonic}. Emerging technologies 
include biometric sensors~\cite{iula2019ultrasound}, haptic feedback systems~\cite{rakkolainen2021survey}, and object detection for autonomous vehicles~\cite{nesti2023ultrasonic}. 
\begin{figure*}[ht!]
    \centering
    \includegraphics[width=0.9\linewidth]{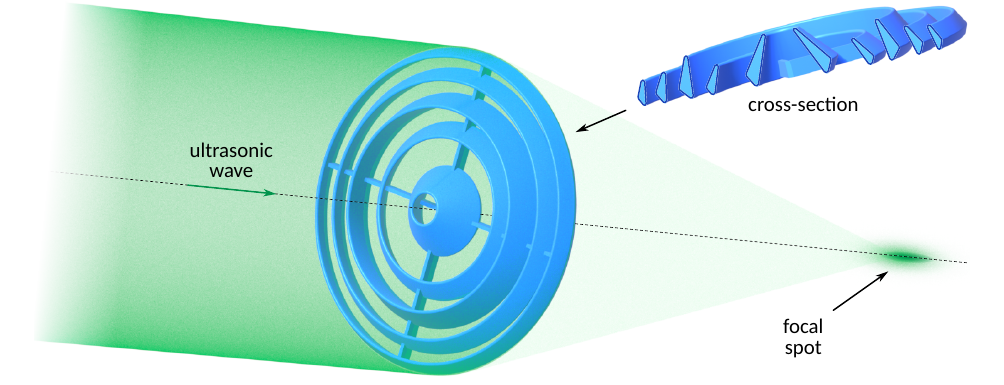}
    \caption{\textbf{Concept of the work.} Artistic illustration of the considered system consisting of a lens made of rings with triangular cross-sections. The lens allows for focusing ultrasound in the transmission zone.}
    \label{fig:concept}
\end{figure*}
Typical approaches forming the foundation of focusing devices vary from phased arrays and geometric focusing to Fresnel lenses and metastructures. The high 
degrees of freedom and tunability, combined with small overall dimensions, make metastructures a promising concept for next-generation devices~\cite{ma2022acoustic}. Recent advances in the field of meta-lenses also include 
wide-field-of-view lenses with reduced aberrations~\cite{lee2024wide}, devices for broadband focusing using soft~\cite{dong2025soft} and nonlocal structures~\cite{yang2025nonlocal}, reconfigurable systems based on Moiré lenses~\cite{yuan2025continuously}, stretchable Fresnel zone plates~\cite{xia2020ultrasonic}, and origami-inspired structures~\cite{le2025reconfigurable}.
Metastructure-based underwater lenses also include implementations based on various gradient-index structures~\cite{martin2010sonic,ren2022underwater} and phononic crystals~\cite{ruan20193d,huang2021frequency,li2021focus}, Luneberg lenses~\cite{kim2022threedimensional} and lattices~\cite{allam20203dprinted,kim2021poroelastic}, soft~\cite{jin2019flat} and impedance-matched metasurfaces~\cite{aljahdali2016high}. 

Despite the variety of designs, efficient ultrasound focusing in water with passive planar structures remains a challenging engineering task. One problem is the typically low contrast in acoustic impedance between water and the material the structure is made of. 
Consequently, a portion of the wave energy propagates into the structure, and the structural vibrations alter the acoustic field and disturb the intended functionality. To reduce the energy transfer at the acousto-structural interface, structures can be made of metal, but the associated manufacturing procedure might be rather complicated, especially when geometric sizes are small. The proposed design helps address these issues, as the developed lens has high transmission and can be made from polymer materials using conventional 3D-printing techniques. 
We present the design, analysis, and experimental verification of a diffration-based lens for efficient ultrasound focusing in water [see~Fig.~\ref{fig:concept}]. The lens consists of concentric rings with triangular cross-sections, which collectively act as a finite-sized chirped diffraction grating. We introduce a systematic design procedure 
that starts with the analytical calculation of the required grating periods to achieve the desired focal point, followed by numerical optimization of the triangular element geometry to control diffraction efficiency. The influence of material parameters and the critical role of acousto-structural interactions on the lens's performance are investigated in detail. Finally, to validate the proposed concept, a prototype is 3D-printed, and its focusing capabilities are confirmed through experimental measurements, demonstrating a practical approach to creating efficient, easy-to-manufacture underwater acoustic lenses.

\section{Results}
\subsection{System Description}
\begin{figure*}[htbp!]
    \centering
    \includegraphics[width=0.95\linewidth]{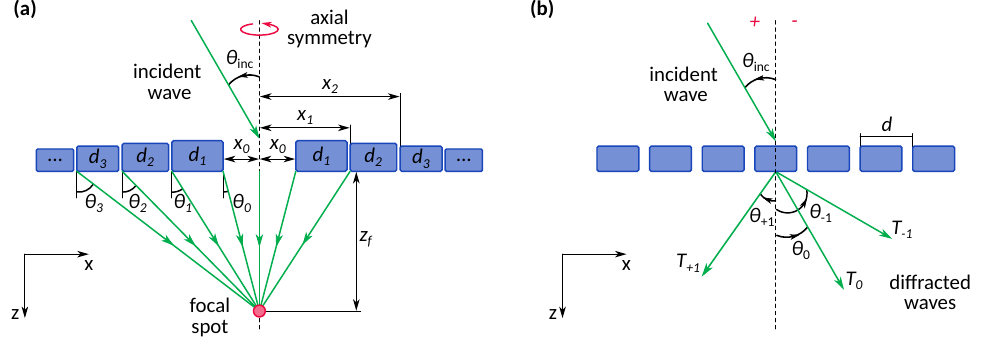}
    \caption{\textbf{Schematic geometry of the lens.} (a) Schematic illustration of the axially symmetric lens consisting of gratings with different periods $d$. It is assumed that the lens is characterized by a gap with the width $x_0$. The focal point is located at a distance $z_f$ from the lens. (b) Schematic illustration of a diffraction grating with a period $d$. }
    \label{fig:geometric_design}
\end{figure*}

The considered system consists of a planar metastructure placed in a uniform water environment with a speed of sound of $\SI{1500}{\meter/\second}$. It is assumed that the normally incident ultrasonic plane wave is focused by the structure on a spot located in the transmission zone [see~Fig.~\ref{fig:concept}]. 
Focusing in this case is achieved via the combination of several diffraction gratings arranged in such a way that diffracted waves converge at a desired focal spot~[see~Fig.~\ref{fig:geometric_design}(a)]. The design procedure implies the development of 2D gratings for which transmission in a specific diffraction channel is maximized [see~Fig.~\ref{fig:geometric_design}(b)]. The lens is then constructed by the revolution of the set of finite-size gratings with respect to the axis along which the incident field propagates, similarly to the design proposed in Chiang~et~al.~\cite{chiang2021scalable}. 

The geometry of the lens implies that the diffraction angles of the gratings must satisfy the relation
\begin{equation}
	\tan\theta_{n, m} = \frac{x_n}{z_f},
\end{equation}
where $n$ denotes the number of the grating (counting from the central axis), $m$ is the diffraction channel, $z_f$ is the focal length, and $x_n$ is the distance from the central axis to the corresponding grating. Here, it is assumed that the angle $\theta_{n}$ is the angle between the normal of the grating and the diffracted ray drawn from the edge of the grating to the focal point. The value of $x_n$ in this case can be defined recursively as
\begin{equation}
	x_n = x_{n-1} + d_n N_n,
\end{equation}
where $d_n$ is the period of the corresponding grating, and $N_n$ is the number of elements in the grating along the $x$-axis. It should be noted that the finite width of the gratings results in ambiguity in the definition of $x_n$. For example, if the diffracted ray is 
traced from the other edge of the grating or from its center, the diffraction angle will be slightly different to yield the same focal point. This condition cannot be satisfied (unless the grating is chirped), which means that the finite size of the grating inevitably results in elongation of the focal spot along the $z$-axis. Therefore, the focal spot size
depends on the grating width.

Given the provided geometric relations, the grating parameters that yield the desired diffraction angles can be determined. Specifically, the period must satisfy the grating equation~\cite{palmer2020diffraction},
\begin{equation}
	\sin\theta_{\mathrm{in}} + \sin\theta_{n,m} = \frac{m \lambda}{d_n},
\end{equation}
where $m$ is the diffraction order, $\lambda$ is the wavelength of the incident field, and $\theta_{\mathrm{in}}$ is the angle of incidence. The convention utilized here implies that the diffraction angles are negative for negative orders, while the angles of the positive orders and the angle of incidence are positive.
For the sake of generality, the period, as well as $x_n$ and $z_f$, are normalized on the wavelength using the following notation:
\begin{equation}
	d_n = \tilde{d}_n/\lambda, ~~~ \tilde{x}_n = x_n/\lambda, ~~~ \tilde{z}_f = z_f/\lambda.
\end{equation}
This procedure is done not only to simplify 
subsequent derivations, but also to highlight that the considered structures are scalable, so that the lens designed for one frequency can be resized to work at other frequencies. However, it should be noted that thermo-viscous effects are poorly scalable when structure sizes are close to viscous boundary layer thickness~\cite{melnikov2022microacoustic}.

Combining the grating equation with geometric considerations, it is possible to derive the recursive equation for the grating periods. As discussed above, 
minimizing the focal spot size requires minimizing the grating width, so it is reasonable to consider the case $N_n = 1$, where each grating consists of a single element. To simplify the design, it is also assumed that the incident field propagates normally to the lens, meaning that the resulting equation can be written as
\begin{multline}
    \tilde{d}_n^4 + 2 \tilde{x}_{n-1} \tilde{d}_n^3 + \tilde{d}_n^2 \left(\tilde{x}_{n-1}^2 - m^2 \right) - \\ 2 m^2 \tilde{x}_{n-1} \tilde{d}_n - \tilde{r}_{n-1}^2 m^2 = 0,
\end{multline}
such that $\tilde{r}_n^2 = \tilde{x}_{n}^2 + \tilde{z}_f^2$.
The equation is the same for both positive and negative diffraction orders, highlighting the system's symmetry.
In this case, once the gratings for one half of the lens are designed, the other half can be obtained by mirroring across the $z$-axis. From the grating equation, it can also be concluded that the period is minimal for $m = \pm 1$ and the opening of higher diffraction orders requires larger gratings. Therefore, considering $m > 1$ is unreasonable.

The obtained polynomial equation is solved numerically using MATLAB. 
The resulting values for the required periods and diffraction angles are listed in Table~\ref{tab:comparison}, where it is assumed that the focal length and central gap are fixed at arbitrarily chosen values  $z_f = \SI{24}{\milli\meter}$ and $x_0 = \SI{0.9}{\milli\meter}$. Taking into account the specifics of the measurement setup, the frequency of the incident field is fixed at $\SI{1}{\mega\hertz}$.

\begin{table}[htbp!]
    \newcolumntype{Y}{>{\centering\arraybackslash}X}
    \renewcommand{\arraystretch}{1.2}
    \centering
    \caption{\textbf{Required grating periods and diffraction angles.}}
    \label{tab:comparison}
    \begin{tabularx}{0.9\linewidth}{YYY}
        Grating number & Period (mm) & $\theta_{-1}$ (deg) \\
        \hline
        1 & 5.68 & 15.32 \\
        2 & 3.78 & 23.35 \\
        3 & 3.07 & 29.23 \\
        4 & 2.69 & 33.89 \\
        5 & 2.45 & 37.74 \\
    \end{tabularx}
\end{table}

\subsection{Design of Gratings}
\begin{figure*}[htbp!]
    \centering
    \includegraphics[width=0.95\linewidth]{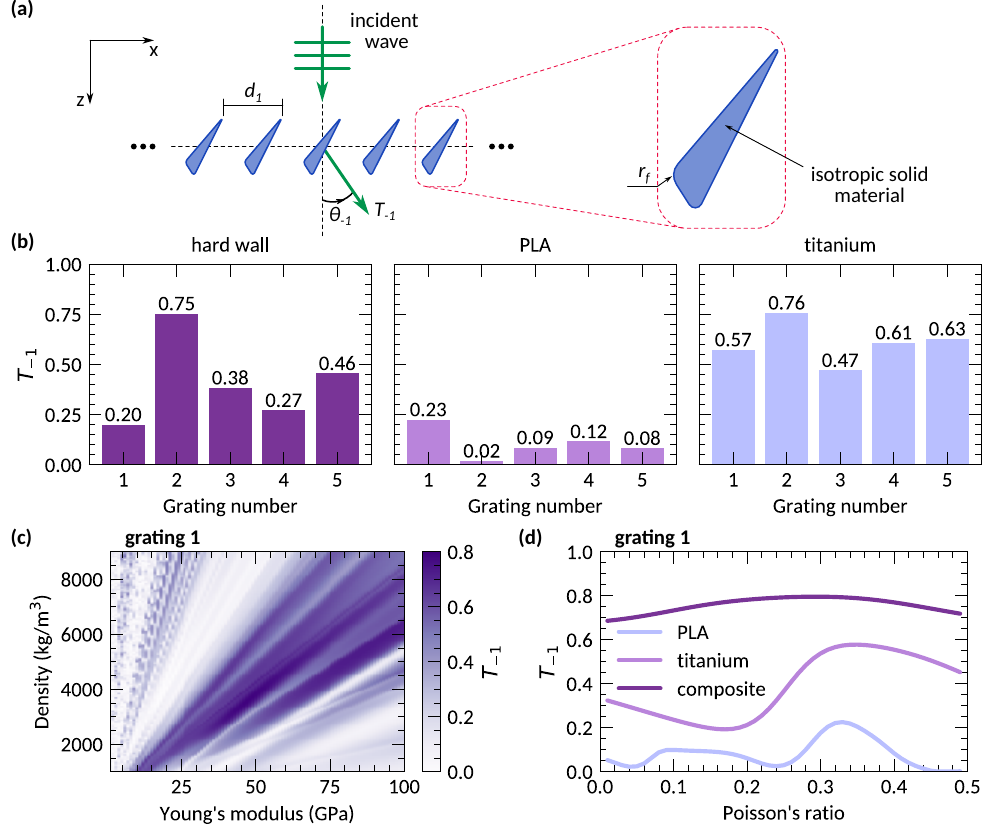}
    \caption{\textbf{Grating transmission.} (a) Schematic illustration of the diffraction grating consisting of periodically arranged triangular elements made of isotropic solid material. The incident plane wave has the frequency $\SI{1}{\mega\hertz}$. It is assumed that the angles of the triangles can be rounded, such that the fillet radius is $r_f$. (b) Transmission coefficient for gratings made of different materials. (c) Transmission coefficient into the $- 1$ channel, $T_{-1}$, of the grating $1$ as a function of density and Young's modulus of the grating elements. Here, Poisson's ratio is fixed at $0.33$. (d) The dependence of $T_{-1}$ on the Poisson's ratio for the grating $1$.}
    \label{fig:grating_transmission}
\end{figure*}

Once the required periods and angles are defined, the next step is to determine the geometry of the grating elements that maximizes transmission in the $m = \pm 1$ channel under consideration. 
Following the design procedure based on physical intuition and optimization provided by the in-built modules of COMSOL Multiphysics and genetic algorithms, the developed grating elements are triangles made of a solid isotropic material characterized by the density $\rho$, the Young's modulus $E$,
and the Poisson's ratio $\nu$ [see Fig.~\ref{fig:grating_transmission}(a)]. Specific examples of grating materials include polylactic acid (PLA) and titanium, such that the material parameters of PLA are assumed to be $E = \SI{3.145}{\giga\pascal}$, $\rho = \SI{1240}{\kilogram/\meter^3}$ and $\nu~=~0.33$, while for titanium $E = \SI{105}{\giga\pascal}$, $\rho = \SI{4940}{\kilogram/\meter^3}$ and $\nu = 0.33$. In addition, the case where a hard boundary condition is applied to all walls of the elements is considered, which implies an absolutely rigid material. 

All gratings exhibit an insignificant total reflection coefficient below $0.01$ (see Supplementary Information), indicating that nearly all incident energy is transmitted or absorbed. At the same time, the transmission coefficient into the $-1$ diffraction channel depends significantly on the material properties of the triangular elements [see Fig.~\ref{fig:grating_transmission}(b--d)]. For example, the grating $1$ is characterized by $T_{-1}$, which is equal to just $0.16$ for the case of PLA, but can reach almost $0.8$ if the material is characterized by density $\rho = \SI{3650}{\kilogram/\meter^3}$ and $E = \SI{48}{\giga\pascal}$, which is an uncommon combination, but probably reachable in composite materials. Considering the whole parametric space of density and Young's modulus, it can be concluded that the desired transmission coefficient is typically low, although some combinations of $\rho$ and $E$ result in $T_{-1} \geq 0.5$. At the same time, while the Poisson's ratio affects the transmission coefficient as well, the dependence of $T_{-1}$ on the Poisson ratio is less significant than for the density and Young's modulus.

\begin{figure*}[ht!]
    \centering
    \includegraphics[width=0.95\linewidth]{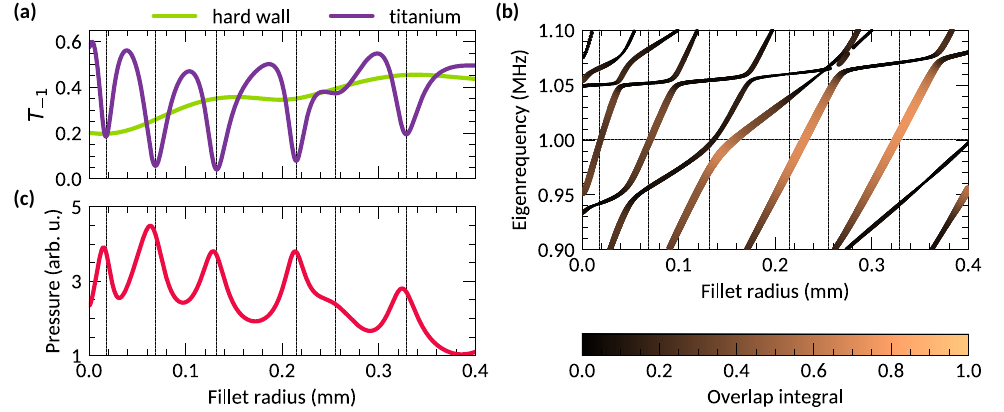}
    \caption{\textbf{Grating eigenmodes.} (a) Transmission coefficient for the $-1$ diffraction channel as a function of the fillet radius of the triangle vertices. Dashed vertical lines indicate the positions of $T_{-1}$ maxima. (b) Structural eigenmodes of triangular elements. Color indicates the value of the overlap integral between the structural mode excited by the acoustic wave at $\SI{1}{\mega\hertz}$ and the corresponding structural eigenmode. Dot size is also proportional to the value of the overlap integral. (c) Pressure inside the triangular element is averaged over its area and normalized by the pressure of the incident field. All panels are obtained for the grating with the sequential number $1$. The elements are made of titanium.}
    \label{fig:grating_overlap}
\end{figure*}

The sensitivity of transmission properties to material parameters indicates that the redistribution of energy across diffraction channels is affected by mechanical vibrations induced in solid elements. Acousto-structural coupling effects are analyzed in relation to the deformation of the grating elements, specifically the fillet radius $r_f$, since the vertices are anticipated to be rounded
during the manufacturing process. When the boundaries of the grating represent sound hard walls, the dependence of $T_{-1}$ on fillet radius $r_f$ is smooth and non-oscillatory [see~Fig.~\ref{fig:grating_overlap}(a) green solid line]. In contrast, the transmission coefficient of the titanium grating is highly sensitive to the fillet radius, and the dependence is characterized by a set of maxima and minima such that the value of $T_{-1}$ might drop nearly to zero [see~Fig.~\ref{fig:grating_overlap}(a) purple solid line]. 
The positions of the minima correlate with the pressure maxima inside the grating elements~[see~Fig.~\ref{fig:grating_overlap}(c) red solid line], and high transmission is associated with the dips in pressure, although the peak matching 
is not exact. To explain the underlying effects, structural eigenmodes of standalone triangular elements are considered. Each value of $r_f$ is characterized by a set of modes, and Fig.~\ref{fig:grating_overlap}(b) shows that the spectral positions of the dips in $T_{-1}$ match the positions of the eigenmodes at $\SI{1}{\mega\hertz}$, though not always exactly. However, the spectral width of mechanical resonances is typically broad, and their excitation 
remains possible despite detuning, though not with maximal efficiency. The contribution of structural eigenmodes to vibrations of grating elements excited by the acoustic wave can be analyzed by calculating the overlap integral Eq.~\eqref{eq:overlap}. As expected, the overlap integral might be high regardless of the detuning between the incident wave and the structural eigenmode, as can be observed in Fig.~\ref{fig:grating_overlap}(b), with the light color of the overlap integral color code. Therefore, the field distribution inside the grating element excited by the acoustic waves should demonstrate features of several eigenmodes located at the nearby frequencies, in accordance with the weight of contribution, which is indeed the case. Following this analysis, it can be concluded that the dips in the transmission coefficient in the considered $-1$ diffraction channel are associated with the acousto-structural interactions and the excitation of structural eigenmodes, leading to a detuning of a single element scattering behavior by mechanical vibrations.

\subsection{Focusing}
Once the gratings have been designed, they are combined to form a lens. Specifically, the lens is formed by taking a single element from each grating and placing them sequentially along the $x$ axis, so that the element with the smallest period is furthest from the origin. Along the $z$ axis, all elements are aligned in such a way that the lowest vertex of each triangle is located at $z = 0$. The lens is then formed by revolution of the elements about the $z$ axis, with the central gap size set to $x_0 = \SI{0.9}{\milli\meter}$, as used in the design of the grating elements. To meet realistic sample manufacturing conditions, the fillet radius $r_f$ is set to \SI{0.144}{\milli\meter}, which is limited by the accuracy of the 3D printer used.

\begin{figure*}
    \centering
    \includegraphics[width=0.95\linewidth]{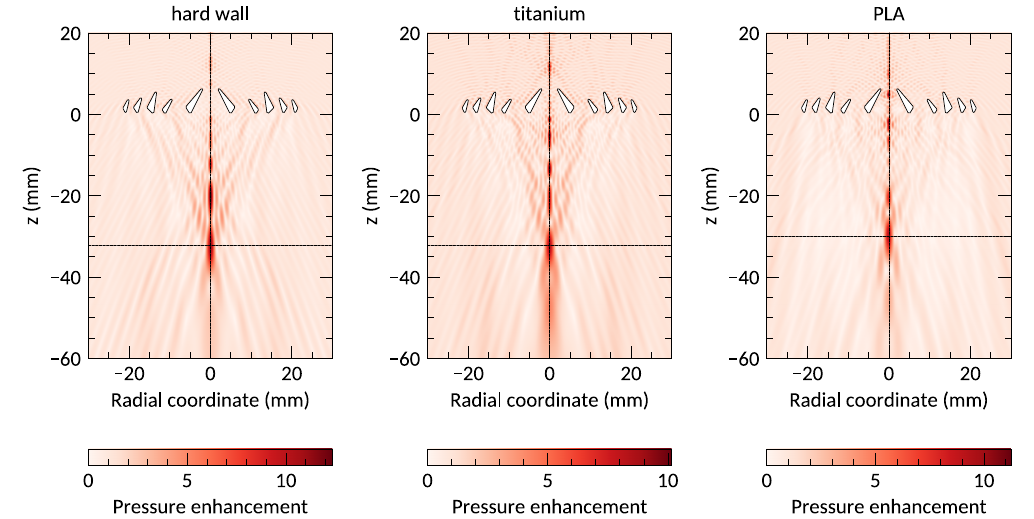}
    \caption{\textbf{Comparison of lenses made of different materials.} In all cases, the frequency of the incident field is \SI{1}{\mega\hertz}. Dashed lines indicate the position of the main focal spot. The fillet radius is $r_f = \SI{0.144}{\milli\meter}$ for all vertices.}
    \label{fig:lens_materials}
\end{figure*}

The results obtained from the calculations indicate that focusing is achieved for all materials, and the position of the main focal spot is nearly the same \hbox{(\SIrange{30}{33}{\milli\meter})}[see~Fig.~\ref{fig:lens_materials}]. 
All lenses demonstrate low reflection, as expected from the analysis of grating elements. At the same time, despite the low transmission coefficient of the gratings, the PLA lens is preferred because it has the fewest side spots.

\begin{figure*}[htbp!]
    \centering
    \includegraphics[width=0.9\linewidth]{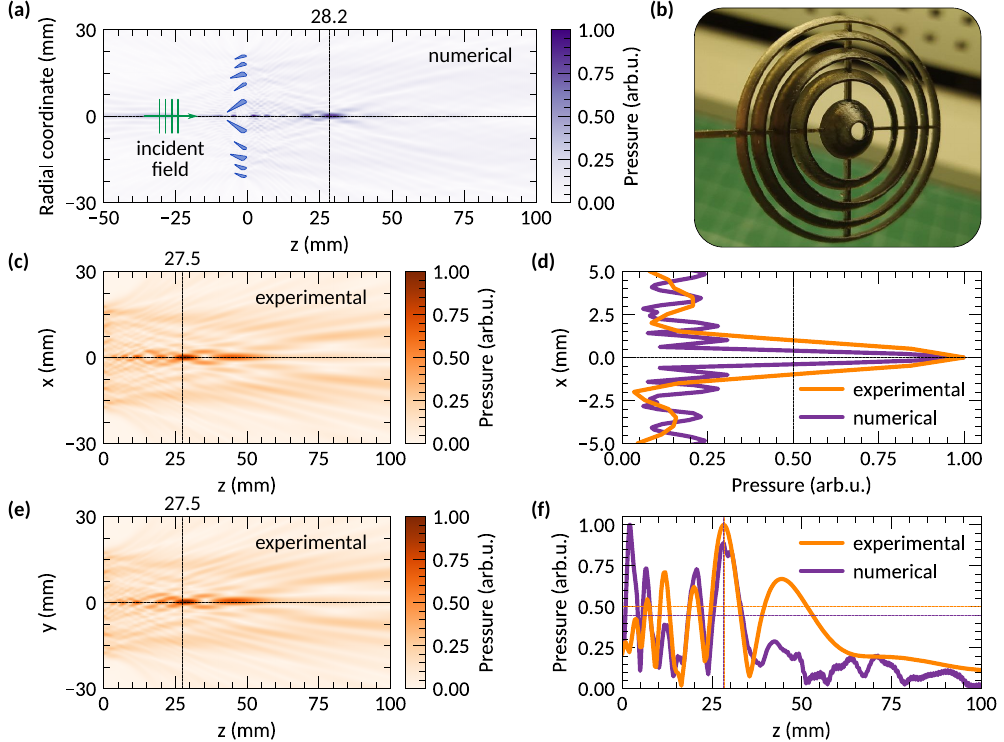}
    \caption{\textbf{Experimental verification.} (a) Numerically calculated scattered field distribution normalized on the pressure of the incident field. (b) Photo of the manufactured sample. (c) Measured pressure field distribution in the $x$-$z$ and $y$-$z$ planes. (d) Pressure amplitude as a function of $x$ coordinate for $y = \SI{0}{\milli\meter}$ and $z = \SI{27.5}{\milli\meter}$.
    (e) Measured pressure field distribution in the $y$-$z$ plane.
    (f) Pressure amplitude as a function of $z$ coordinate for $x = \SI{0}{\milli\meter}$ and $y = \SI{0}{\milli\meter}$.}
    \label{fig:lens_MSU}
\end{figure*}

For experimental verification, two types of lenses were manufactured: one using stereolithography (SLA) and another using fused deposition modeling (FDM), both using PLA filament. To fix the construction, the lenses are supplemented by two tiny balks, 
one of which is elongated in one direction to serve as a holder
for positioning in the setup [see~Fig.~\ref{fig:lens_MSU}(a)]. All geometrical values are rounded 
to the nearest tens of millimeters
to match the accuracy of the utilized 3D printers (see Methods). The radius of the vertex fillets is estimated at \SI{0.144}{\milli\meter}.

Figure~\ref{fig:lens_MSU} demonstrates the results obtained with the SLA lens, while the measurements provided with the FDM lens are presented in Supplementary Information. According to numerical calculations [see~Fig.~\ref{fig:lens_MSU}(b)], the maximum of the main focal spot is located at an approximate distance of \SI{28}{\milli\meter} or $18\lambda$ from the lens, although there are small secondary spots with amplitudes comparable to the amplitude of the main one. The experimental results agree well with the calculations.

\section{Discussion}
\begin{figure*}[ht!]
    \centering
    \includegraphics[width=0.95\linewidth]{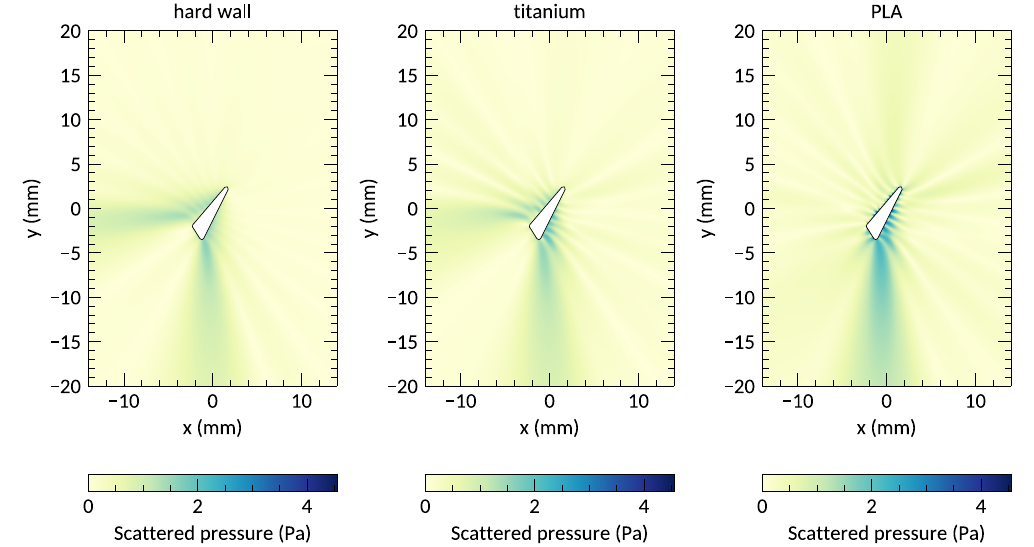}
    \caption{\textbf{Scattering by a single triangular element.} The geometry of the element is fixed, while the material parameters differ. The fillet radius is $r_f = \SI{0.144}{\milli\meter}$ for all vertices.}
    \label{fig:triangle_scattering}
\end{figure*}

It is necessary to highlight that the lens is made of single elements rather than gratings, a distinction that must be considered. Considering each 2D element separately [see~Fig.~\ref{fig:triangle_scattering}], such that the incident plane wave propagates in the $-y$ direction, it can be concluded that the field scatters in two principal directions, one of which is along the $x$-axis, and another one propagates at a small angle with respect to the $y$-axis (in the negative direction). In the case of the PLA-made element, almost all scattered fields are directed along the $y$-axis, contrary to the titanium and rigid elements. 

\begin{figure*}[htbp!]
    \centering
    \includegraphics[width=0.95\linewidth]{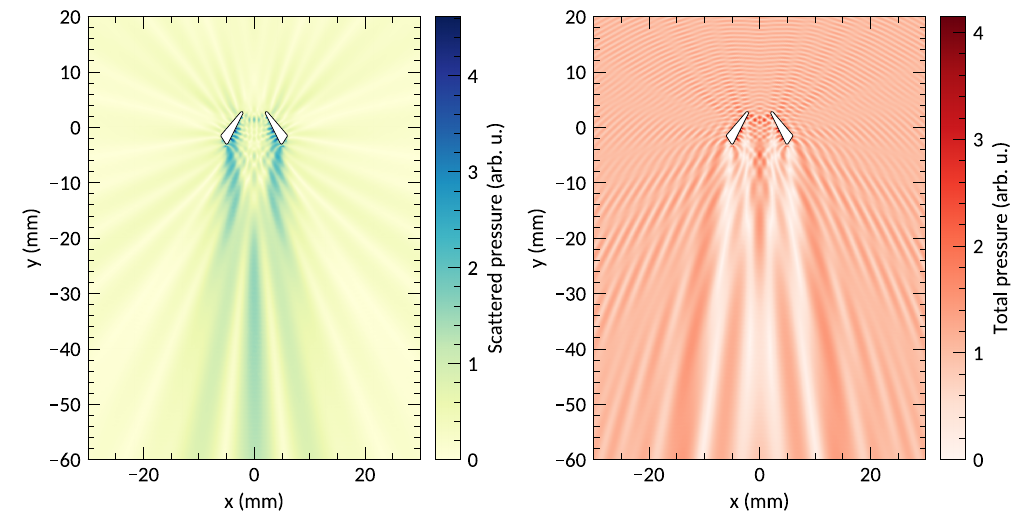}
    \caption{\textbf{Diffraction from a pair of triangular elements.} The elements correspond to the grating with the sequential number $1$. Material parameters correspond to PLA, while the fillet radius is $r_f = \SI{0.144}{\milli\meter}$ for all vertices.}
    \label{fig:pair_pressure}
\end{figure*}

When the element is mirrored with respect to the $y$-axis, the field distribution changes, and a diffraction pattern with several maxima is observed [see~Fig.~\ref{fig:pair_pressure}]. The addition of elements further deforms the diffraction pattern, so that in a final 3D lens, a distinct focal spot is observed. Therefore, it can be concluded that the lens essentially behaves as a finite-size chirped grating, enabling focusing via diffraction. In this sense, the periods and corresponding diffraction angles play a major role in lens design, though optimizing the grating elements helps identify geometries that minimize reflection.

Despite the demonstrated ultrasound focusing, the results presented could be further improved. For instance, the positioning of elements within a lens affects the field, partly due to geometric approximations. Therefore, it is expected that the geometric parameters of the grating elements and lenses can be further tuned to improve results and reduce the number of secondary spots. Also, it should be assumed that apart from triangular elements, other geometries providing the same result might exist. To take these considerations into account, the lens might be designed as a single object rather than a set of gratings.

The advantages of the developed lens, compared with some recently demonstrated diffraction-based and Fresnel zone plate lenses, should also be discussed. For example, the Fresnel lens demonstrated in Calvo~et~al.~\cite{calvo2015thin} focuses ultrasound in the reflection plane. 
In a more recent work, see Ghasemishabankareh~et~al.~\cite{ghasemishabankareh2026highfrequency}, the investigated high-frequency lenses are characterized by a large focal spot size (in terms of the wavelength). At the same time, the obtained results are comparable with those presented in Refs.~\cite{tarrazo-serrano2019acoustic, lu2026phasereversal,li2026simplified}, which, however, lack the practically important analysis of acousto-structural interactions, which is the key part of the presented work, as vibrations induced in meta-atoms might significantly affect their properties.

To conclude, the developed lens enables ultrasound focusing in the far-transmission zone. The lens features a simple geometry and can be manufactured with conventional 3D printers. Specifically, the design approach is based on tuning 2D gratings in Cartesian space, which are subsequently used to construct an axially symmetric structure. This direct transition between spatial dimensions simplifies the structure's geometry and the design procedure. Numerical analysis performed in this work indicates that the design steps should incorporate the analysis of acousto-structural interactions affecting the diffraction channels of gratings and the focusing efficiency of a final lens. A good agreement between the measured and calculated field distributions indicates that the focusing is robust against fabrication errors. Therefore, the developed procedure might be useful for designing realistic passive devices to focus acoustic fields in water. 

\section{Methods}

\subsection{Numerical Calculations}
Numerical calculations are conducted in COMSOL Multiphysics. The diffraction gratings are modeled as 2D systems using the ``Pressure Acoustics, Frequency Domain'' and ``Solid Mechanics'' physics, with the corresponding ``Acoustic-Structure'' boundary condition applied to the boundaries of the triangles. The incident wave is introduced as the background pressure field with the amplitude 
\begin{equation}
    p_{\mathrm{inc}} = p_0 \eul^{-\ima k_x x + \ima k_y y},
\end{equation}
where $p_0 = \SI{1}{\pascal}$ and $k_x$, $k_y$ are the corresponding projections of the wavevector on the $x$- and $y$-axis, respectively. The transmission coefficients are calculated as
\begin{equation}
    T_m = \frac{|A_m|^2 \cos\theta_m}{|A_{\mathrm{inc}}|^2 \cos\theta_{\mathrm{inc}}},
\end{equation}
where $A_{\mathrm{inc}}$ is the amplitude of the incident field,  $\theta_{\mathrm{inc}}$ is the angle of incidence, $m$ is the diffraction order, $\theta_m$ is the diffraction angle, and $A_m$ is the amplitude of the wave transmitted into the $m$-th channel. The amplitudes are calculated as the pressure averaged over a surface located in the far zone of the grating (at a distance of $10$ wavelengths):
\begin{equation}
    A_m = \frac{1}{S} \iint\limits_{\partial S} p_t\eul^{\left[-\ima k_{x_m} x + \ima k_{y_m} y \right]}\dif{S},
\end{equation}
where $p_t$ is the total pressure, and the components of the wavevector are defined as
\begin{gather}
    k_{x_m} = k_0 \sin\theta_{\text{inc}} - \frac{2 \pi m}{d},
    \\
    k_{y_m} = \sqrt{k_0^2 - k_{x_m}^2},
\end{gather}
such that $k_0$ is the wavenumber in water with the speed of sound $c_w = 1500$~m/s and $d$ is the grating period. 

Finite lenses are modeled as 2D axially symmetric systems, but in this case, the ``Thermoviscous Acoustics, Frequency Domain'' physics is used, and the entire modeling domain is surrounded by a perfectly matched layer (PML). All other model parameters remain the same as for the diffraction gratings. The detailed design procedure for the lens and grating elements is described in Supplementary Information.

The overlap integral is calculated as
\begin{equation}
	M = \dfrac{\left| \int \mathbf{u}_1 \mathbf{u}_2^* ~ \mathrm{d}A \right|^2}{\int \mathbf{u}_1 \mathbf{u}_1^* \mathrm{d}A ~ \int \mathbf{u}_2 \mathbf{u}_2^* \mathrm{d}A},
    \label{eq:overlap}
\end{equation}
where $\mathbf{u}_1$ is the displacement field in the triangle excited by the acoustic wave at \SI{1}{\mega\hertz}, $\mathbf{u}_2$ is the displacement field of an eigenmode, $\mathbf{u}_{1,2}^*$ is the complex conjugation of the corresponding function, and $A$ is the area of the triangle.

\subsection{Measurements}
Measurements are performed using the acoustic holography technique~\cite{sapozhnikov2015acoustic}. The lenses are manufactured using 3D printing. Namely, two lenses are produced: one via stereolithography (SLA) and another via the fused deposition modeling (FDM), both using the polylactic acid (PLA). 
To connect the rings, the lens is supplemented by two tiny balks, one of which is elongated in one direction to serve as a holder for positioning in the setup. All measurements are performed at $1$ MHz.

\section{Data availability}
The data that support the plots in this work are available from the corresponding author upon reasonable request.

\begin{acknowledgments}
The authors thank Sergey Krasikov, David Powell, Yan Kei Chiang, Sören Köble, and Polina Kapitanova for fruitful discussions and useful comments.
\end{acknowledgments}

\section{Author contributions}
M.K. suggested the idea, developed the concept of the work and performed numerical calculations and designed the structure; S.T. 
performed experimental measurements; A.M.
and M.M. contributed to the analysis of the obtained results; A.M., M.M., and S.M.
supervised the project. All authors contributed to the writing and editing of the manuscript.

\section{Competing interests}
The authors declare no competing interests.

\bibliographystyle{ieeetr}
\bibliography{references.bib}

\end{document}